# Information-Condensed EEG Representations for Open-World Auditory Attention Decoding

Xue Yuan, Haoran Duan, Haijie Shang, Haotian Liu, Ning Jiang, *Senior Member*, *IEEE*, Jiayuan He, *Member*, *IEEE*

***Abstract*—Auditory attention decoding (AAD) from electroencephalography (EEG) remains challenging in open-world scenarios. The inherently low signal-to-noise ratio (SNR) of EEG signals, together with unpredictable distribution shifts induced by variations in acoustic conditions and subjects, severely degrades decoding performance in cross-trial and cross-subject settings. To address this challenge, we propose BottleFlow, a robust AAD framework built upon information condensation, designed to learn generalizable EEG representations by refining representation and enabling distribution-adaptive transformations. First, BottleFlow introduces a spatiotemporal bottleneck to suppress noise and obtain compact task-relevant representations. Second, BottleFlow further incorporates a feature-driven dynamic routing mechanism, which adaptively selects transformation paths according to the latent distributional characteristics of the input features, thereby improving the model’s robustness to unknown distribution shifts. Experiments on a self-collected dataset (N = 31) and the public KUL dataset (N = 16) showed that BottleFlow achieved the highest accuracy across both datasets and evaluation settings, with particularly notable gains in the more challenging cross-subject setting, outperforming the previous state-of-the-art method by up to 5.69%. It also maintained superior performance on higher-noise EEG, demonstrating robustness to signal noise and non-stationary distribution shifts. These results highlight the robustness and generalizability of BottleFlow for EEG-based AAD under non-stationary signal variability, benefiting the development of practical neuro-steered hearing systems.**

## I. INTRODUCTION

Based on neural entrainment to speech envelopes [1], [2], [3], [4], [5], non-invasive electroencephalography (EEG)-based auditory attention decoding (AAD) enables target speaker identification in multi-talker scenarios [6]. This ability is essential for neuro-steered hearing systems, where a hearing device needs to infer the listener’s attended speaker from continuous EEG signals and enhance the target speech accordingly [7]. For such systems to be practical, AAD models must provide accurate and low-latency decoding from short EEG windows during continuous listening.

This work was supported by the Fundamental Research Funds for the Central Universities under Grant YJ202373, Science and Technology Major Project of Tibetan Autonomous Region of China under Grant XZ202201ZD0001G, 1.3.5 project for Disciplines of 1435 Excellence Grant from West China Hospital under Grant ZYYC22001, and key project from Med-X Center for Manufacturing under Grant 0040206107007.

(Corresponding author: Jiayuan He; Email: jiayuan.he@wchscu.cn).

Xue Yuan, Haijie Shang, Ning Jiang, and Jiayuan He are with National Clinical Research Center for Geriatrics, West China Hospital, Sichuan University, Chengdu, Sichuan 610017, China, and also with Med-X Center for Manufacturing, Sichuan University, Chengdu, Sichuan 610017, China. Haoran Duan is with School of Cyber Science and Engineering, Wuhan University, Wuhan 430070, China. Haotian Liu is with Department of Otolaryngology, West China Hospital, Sichuan University, Chengdu, Sichuan 610017, China.

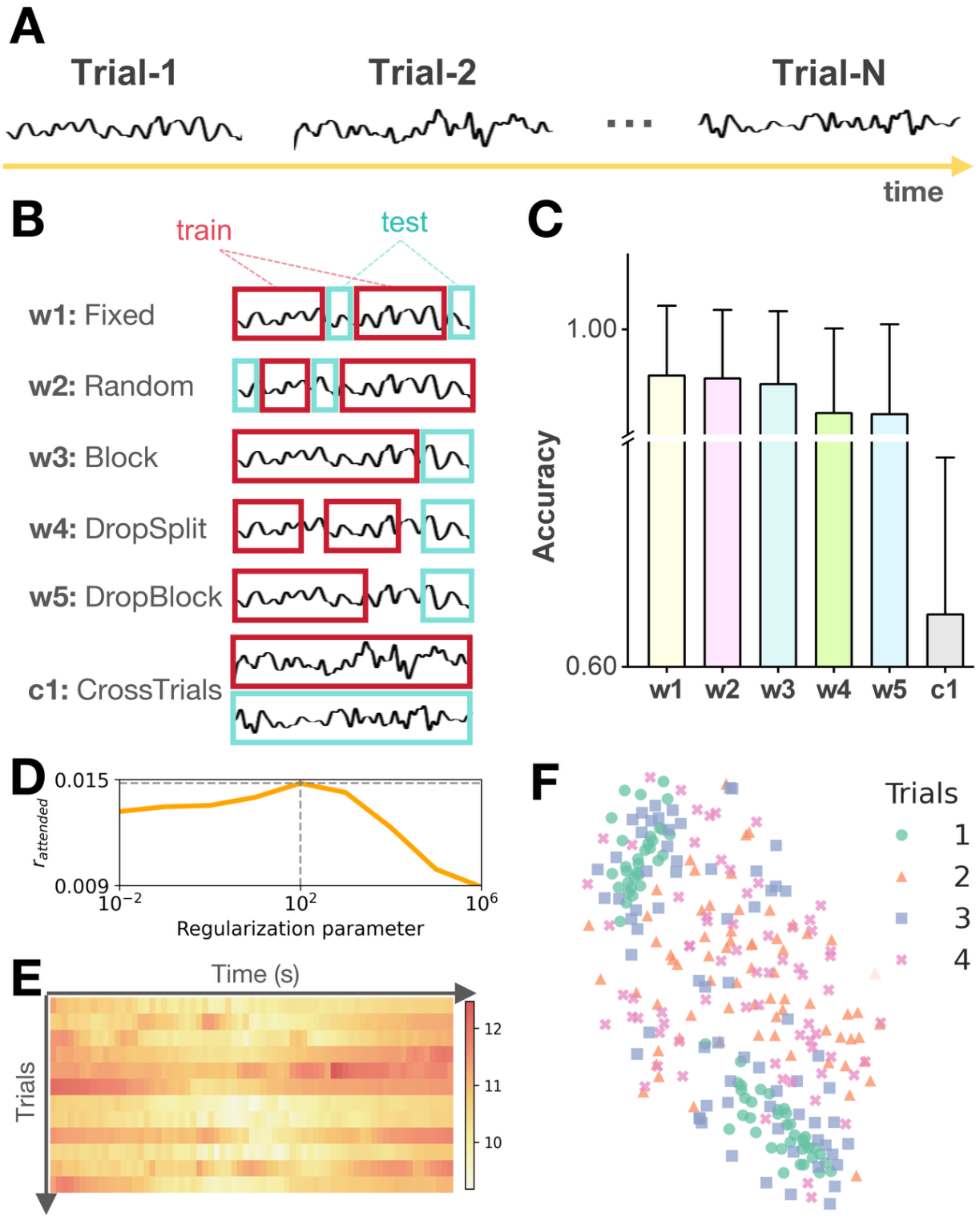

Fig. 1. Generalization difficulty and signal variability in EEG-based auditory attention decoding. (A) Continuous EEG trials. (B) Different evaluation settings, including within-trial splits (*w1–w5*) and cross-trial evaluation (*c1*). In *w1–w3*, training and test samples are drawn from the same trial using different partition strategies, whereas *w4–w5* further discard part of the trial data. In *c1*, training and test samples come from different trials. (C) AAD decoding accuracy under different evaluation settings. Within-trial evaluation shows consistently high accuracy, with limited effects of different split strategies (*w1–w3*) or data-discarding strategies (*w4–w5*). In contrast, accuracy drops markedly under cross-trial evaluation (*c1*), indicating that the main bottleneck of AAD lies in limited out-of-distribution generalization rather than insufficient task fitting. (D) Low reconstruction quality of the auditory stimulus envelope from EEG, suggesting weak task-related neural responses. (E) RMS fluctuations in 1-s windows, showing strong temporal variability in EEG signals both within and across trials. (F) Unpredictable shifts in EEG data distributions, characterized by multi-cluster structures within trials and heterogeneous patterns across trials. Such random variability makes it difficult to predefine EEG signals as fixed source or target domains.

Recent AAD studies have reported high decoding accuracy with very short decision windows of 0.1–1 s [8], [9], [10], [11]. However, these results are often obtained under within-trial evaluation protocols. In such settings, decision windows from the same trial are split into training and testing subsets, allowing the model to exploit trial-specific shortcuts rather than learn patterns that transfer to new trials or subjects. This can lead to trial fingerprinting [12]and overly optimistic performance estimates. In contrast, when evaluated under more realistic open-world brain-computer interface (BCI) scenarios such as cross-trial and cross-subject conditions [13], [14], model performance drops significantly (Fig. 1 C), suggesting that existing AAD models often rely on trial-specific shortcuts that fail to generalize to new trials or subjects.

Existing studies have mainly addressed the generalization problem from two perspectives: enhancing EEG representation learning and reducing distribution shifts through domain adaptation. The first line of research designs powerful EEG encoders, such as spatiotemporal Transformers and hybrid sequence models, to capture temporal dynamics and cross-channel dependencies [15], [16], [17]. Although effective, these methods mainly improve the ability of EEG encoders to model complex neural patterns and may not directly address the core challenge of open-world AAD.

In low signal-to-noise ratio (SNR) of EEG signals [18], attention-related neural responses are often weak (Fig. 1(D)) and are entangled with pronounced endogenous neural noise [19]and task-irrelevant stimulus-evoked responses, allowing highly expressive encoders to easily capture noise-related shortcut features. Our empirical analysis supports this concern: discarding part of the decision windows within a trial barely affects intra-trial performance, whereas performance drops sharply under cross-trial open-world BCI scenarios (Fig. 1(C)). This suggests that models tend to exploit trial-specific noise rather than task-relevant neural responses. Thus, we hypothesize that open-world BCI generalization requires suppressing dynamically varying noise, rather than merely designing more powerful encoders.

The second line of research seeks to reduce distribution shifts in AAD through domain adaptation. In open-world BCI scenarios, these shifts are mainly caused by trial variability and subject heterogeneity in EEG signals [20], [21], [22]. In continuous-listening AAD paradigms, such shifts are further intensified by variations in acoustic conditions and fluctuations in physiological states, such as attention and fatigue [8], [23], [24], [25] (Fig. 1(E)). Existing domain adaptation methods usually address this problem by aligning feature distributions between labeled source data and a predefined target domain, for example through Riemannian alignment [26] or prototype-based feature mapping [27]. However, these methods often assume that target-domain data are available before deployment and that source and target domains can be clearly separated. These assumptions are difficult to satisfy in real-world AAD. Neural states can evolve in a highly nonlinear and subject-specific manner [28], [29], leading to unpredictable distribution shifts and making domain boundaries ambiguous and time-varying (Fig. 1(F)). Therefore, predefined domain alignment strategies may be insufficient for capturing the intrinsic variability of EEG signals.

These two approaches implicitly rely on the premise that task-relevant neural patterns can be captured by either increasing representation capacity or aligning feature distributions. However, this assumption breaks down under low-SNR conditions and highly heterogeneous, dynamically evolving data distributions. Consequently, the core challenge of AAD in open-world scenarios lies not in insufficient model capacity or misaligned domain distributions, but how to condense task-relevant neural information from low-SNR EEG while suppressing dynamically varying noise.

To address this challenge, we propose BottleFlow, a robust AAD framework grounded in information condensation. Specifically, BottleFlow introduces two novel modules: (1) BottleNeck module, which constructs a bottleneck architecture in the spatiotemporal domain. By leveraging temporal aggregation and representation distillation, this module suppresses noise-related patterns in coarse-grained features, thereby enhancing the model’s focus on auditory-attention-related neural patterns. (2) PathFlow module, which adaptively activates a sparse subset of specialized experts based on intrinsic feature properties to perform fine-grained feature routing, thereby dynamically adapting to unknown data distributions and enhancing the model’s generalization ability on highly variable EEG data.

Extensive experiments on both self-collected and public datasets demonstrate that BottleFlow significantly improves AAD performance under open-world BCI scenarios. The main contributions of this work are summarized as follows:

(1) We reveal that trial fingerprinting may lead to overly optimistic model evaluation, and show that the limited generalization ability primarily arises from task-relevant neural responses being confounded by dynamically varying noise.

(2) We propose BottleFlow, a representation learning framework based on information condensation, which integrates coarse-grained spatiotemporal compression with fine-grained adaptive routing to suppress noise and learn generalizable, distribution-adaptive EEG representations.

(3) Extensive evaluations show that BottleFlow achieves state-of-the-art generalization performance across multiple datasets in open-world scenarios, including cross-trial and cross-subject conditions, demonstrating its ability to generalize to unknown distributions and highlighting its potential for real-world BCI applications.

## II. METHODOLOGY

### *A. Overview*

We propose BottleFlow, a framework that combines coarse-grained spatiotemporal compression and fine-grained adaptive routing, as shown in Fig. 2(A). Since EEG data in auditory attention paradigms are continuously recorded, we segment the long-trial EEG data $\mathrm{X} \in \mathbb{R}^{N \times C \times T}$ into non-overlapping decision windows. Each decision window corresponds to a short EEG segment $\mathrm{e} \in \mathbb{R}^{C \times L}$ , which is treated as an individual sample and fed into the model for AAD, where $N$, $C, T$, and $L$ denote the number of trials, channels, samples per trial, and samples per window, respectively.

BottleFlow consists of two key modules: BottleNeck and PathFlow. Given the low-SNR EEG signals, the BottleNeck module imposes a spatiotemporal bottleneck to suppress noise and distill task-relevant representations. Building upon this compact representation, PathFlow further introduces feature-driven adaptive routing to handle distribution shifts arising from variations. Thus, BottleNeck performs coarse-grained representation purification, whereas PathFlow enables fine-grained adaptive transformation under unknown and shifting EEG distributions.

## *B. BottleNeck*

In low-SNR EEG signals, weak task-relevant responses are easily dominated by endogenous neural noise and task-irrelevant stimulus-evoked responses, which may cause subsequent encoders to overfit unstable noise patterns. The BottleNeck module is designed to provide a compact and noise-suppressed representation before adaptive routing. It first extracts shallow spatiotemporal features from the input EEG segment using BaseEEG, and then compresses them into compact temporal representations, where the compact encoder performs temporal aggregation and the bottleneck MLP further suppresses redundancy and noise, thereby refining task-relevant information (Fig. 2(B)).

**BaseEEG feature extractor.** In AAD, the goal is to capture discriminative features for sound-source tracking, and shallow structures have been reported to provide more robust representations [30]. To this end, we apply a temporal convolution module $\mathrm{Conv}_t(\cdot)$ with a long 1D filter $(1 \times kt)$ to capture short-term dynamics, and a spatial convolution module $\mathrm{Conv}_s(\cdot)$ with a cross-channel filter $(C \times 1)$ to model inter-electrode coordination from raw EEG $\mathrm{e}$, yielding temporal features $\mathrm{F}^t$ and spatial features $\mathrm{F}^s$.

$$
\begin{aligned}
\mathrm{F}^t &= \mathrm{Conv}_t(\mathrm{e}) \\
\mathrm{F}^s &= \mathrm{Conv}_s(\mathrm{F}^t)
\end{aligned}
\tag{1}
$$

Here, $\mathrm{F}^s$ represents the shallow representation output by BaseEEG.

**Compact encoder**. Directly learning representations in high-dimensional space is prone to capturing unstable noise patterns. To mitigate this issue, we first introduce a compact encoder to suppress transient fluctuations and temporal redundancy. Specifically, we segment the spatial features $\mathrm{F}^s$ using a sliding window with length $K$ and stride $S$, yielding a sequence of temporal patches $\mathrm{F}^a = \{\mathrm{f}_1^a, \mathrm{f}_2^a, \ldots, \mathrm{f}_n^a\}$. For each patch, we perform temporal aggregation via averaging to obtain a compact representation $\bar{\mathrm{F}}^a$. The aggregated features are then projected into a latent space using a projection module $\mathrm{proj}_a(\cdot)$, producing a stable representation $\mathrm{R}^a$:

$$
\begin{aligned}
\bar{\mathrm{F}}^a &= \mathrm{Mean}(\mathrm{F}^a) \\
\mathrm{R}^a &= \phi\left(\mathrm{proj}_a(\bar{\mathrm{F}}^a)\right)
\end{aligned}
\tag{2}
$$

Here, $\mathrm{Mean}(\cdot)$ performs averaging along the temporal dimension within each window; $\mathrm{proj}_a(\cdot)$ is a $1 \times 1$

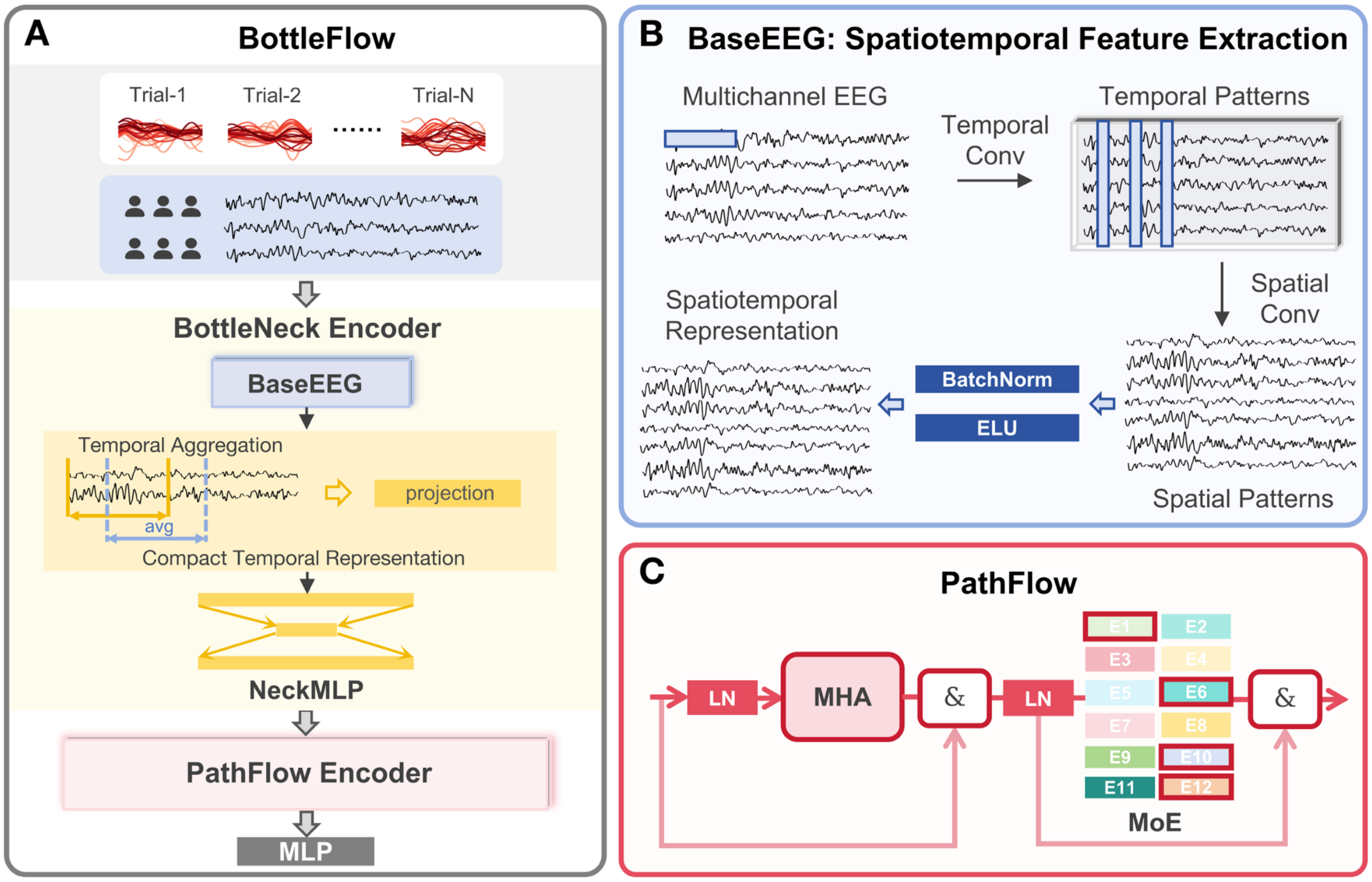

Fig. 2. Overview of the BottleFlow framework. (A) Overall architecture of BottleFlow, which consists of two core modules: BottleNeck and PathFlow. BottleNeck aims to suppress noise interference and improve the purity of task-relevant representations, and it mainly comprises a spatiotemporal feature extractor, (B) BaseEEG, a temporal aggregation module, and a bottleneck MLP, termed NeckMLP. (C) PathFlow mitigates distribution shifts caused by dynamically varying noise through an adaptive routing strategy, thereby enhancing the model’s robustness to non-stationary EEG data.

convolution layer. We employ a convolution module instead of a linear layer here to preserve more local structure at the front end. $\phi(\cdot)$ denotes a dimension-reordering operation.

**NeckMLP**. We further introduce a bottleneck MLP [31] to refine the learned representations. Specifically, the bottleneck MLP consists of a compression module $\mathrm{FC}_c(\cdot)$ and an expansion module $\mathrm{FC}_r(\cdot)$ which project features into a low-dimensional space and then map them back to the original feature dimension. This bottleneck constraint suppresses task-irrelevant noise in latent space, encouraging compact representations. A Stabilized Nonlinear Unit (SNU), defined as $\varphi(\cdot) = \mathrm{ELU}\big(\mathrm{LayerNorm}(\cdot)\big)$, is inserted between the two modules to stabilize feature transformation. The formulation is given as:

$$
\begin{gathered}
\mathrm{f}^c = \mathrm{FC}_c(\mathrm{R}^a) \\
\tilde{\mathrm{f}}^c = \varphi(\mathrm{f}^c) \\
\mathrm{f}^r = \mathrm{FC}_r\big(\tilde{\mathrm{f}}^c\big)
\end{gathered}
\tag{3}
$$

The refined features $\mathrm{f}^r = \{\mathrm{f}_1, \mathrm{f}_2, \ldots, \mathrm{f}_n\}$ are then used for subsequent representation learning and decision-making, where $n$ denotes the number of temporal patches.

### *C. PathFlow*

Although BottleNeck suppresses task-irrelevant noise, the resulting representations may still vary across trials, subjects, and neural states. These variations do not always form clear source or target domains, making predefined domain alignment difficult in open-world AAD. To handle such unknown and shifting distributions, we introduce PathFlow as a feature-driven adaptive transformation module. Instead of aligning all features to a fixed target domain, PathFlow routes each EEG representation through feature-conditioned transformation paths. This allows the model to adapt to heterogeneous EEG patterns while preserving discriminative information for auditory attention decoding (Fig. 2(C)).

Specifically, we integrate a fine-grained Mixture-of-Experts (MoE) network [32] into the static Transformer encoder [33], allowing expert selection to be guided by the intrinsic structure of input features. This design enables adaptive routing across heterogeneous and dynamically shifting data distributions, effectively mitigating the impact of domain uncertainty on generalization. Accordingly, the encoder unit $f(\cdot)$ consists of a Multi-Head Attention (MHA) mechanism and an MoE.

**MHA**. The encoder employs MHA as its core architecture to model complex dependencies across short-term states, i.e., temporal patches. Given the bottleneck-refined representation $\mathrm{f}^r$, the $i^{th}$ attention head projects it into query, key, and value spaces through three learnable linear transformations:

$$
\mathrm{Q}_i = \mathrm{f}^r \mathrm{W}_i^Q, \quad \mathrm{K}_i = \mathrm{f}^r \mathrm{W}_i^K, \quad \mathrm{V}_i = \mathrm{f}^r W_i^V \tag{4}
$$

The scaled dot-product attention is computed as:

$$
\tau_i = \mathrm{SoftMax}\left(\frac{\mathrm{Q}_i {\mathrm{K}_i}^{\mathrm{T}}}{\sqrt{\mathrm{d}_k}}\right) \tag{5}
$$

Here, $\mathrm{d}_k$ denotes the dimensionality of $\mathrm{K}_i$. The attention matrix $\tau_i$ adaptively measures the relevance among temporal patches, thereby emphasizing informative dependencies while suppressing less relevant patterns. The output of each head is then obtained by $\mathrm{O}_i = \tau_i \mathrm{V}_i$. The outputs from all $h$ heads are concatenated:

$$
\tilde{\mathrm{o}} = \mathrm{Concat}(\mathrm{O}_1, \mathrm{O}_2, \ldots, \mathrm{O}_h) \tag{6}
$$

Finally, the multi-head attention representations are fused via a linear projection $\mathrm{proj}_o(\cdot)$, yielding the final output of the MHA, $\mathrm{F} = \mathrm{proj}_o(\tilde{\mathrm{o}})$.

**MoE.** To adaptively model heterogeneous and dynamically shifting feature distributions, we replace the conventional feed-forward network (FFN) in the Transformer encoder with a fine-grained MoE module. The standard FFN applies a shared transformation to all inputs, which may be insufficient under open-world conditions where domain boundaries are ambiguous and domain-related variations are unknown. In contrast, the proposed MoE decomposes the MHA output $\mathrm{F}$ into multiple expert-specific transformation paths and dynamically activates a sparse subset of experts according to the intrinsic structure of the input features.

Specifically, the MoE module contains $l$ fine-grained experts $E = \{\mathrm{MLP}_e^1(\cdot), \mathrm{MLP}_e^2(\cdot), \ldots, \mathrm{MLP}_e^l(\cdot)\}$, and a gating network $G_\theta(\cdot)$. Given the MHA output $\mathrm{F}$, the gating network computes normalized routing weights over all experts:

$$
g = \mathrm{SoftMax}\big(G_\theta(\mathrm{F})\big) \tag{7}
$$

The top-$k$ experts are then selected according to these routing weights:

$$
S_k = \mathrm{TopK}(g, k), \qquad k \leq l \tag{8}
$$

where $S_k$ denotes the index set of the activated experts. Each selected expert independently transforms $\mathrm{F}$ into an expert-specific representation:

$$
\varepsilon^j = \mathrm{MLP}_e^j(\mathrm{F}), \qquad j \in S_k \tag{9}
$$

The MoE output is computed as the weighted aggregation of the selected expert outputs:

$$
\mathrm{f}^k = \sum_{j \in S_k} g^j \, \varepsilon^j \tag{10}
$$

Through this sparse and feature-dependent routing mechanism, the encoder can assign different inputs to specialized transformation paths, enabling implicit decomposition of domain-related variations without relying on predefined domain labels. Finally, $u$ encoder units are stacked to form the feature extractor, followed by a classifier, $\Phi(\cdot) = \mathrm{SoftMax}\big(\mathrm{MLP}_{cl}(\cdot)\big)$, for the final sound-source tracking decision.

## III. EXPERIMENTS

### *A. Experimental Settings*

***1) Datasets*** We conducted a comprehensive evaluation of the proposed method on both our self-collected CMAAD dataset and the widely used public dataset KUL [25] as shown in Table I. The channel layouts used in both datasets are illustrated in Fig. 3.

TABLE I
DETAILS OF TWO DATASETS USED IN THE EXPERIMENTS.

| Datasets | Subjects | Trials | Channels | Sound sources | Duration (minutes) | Stimulus Language |
| --- | --- | --- | --- | --- | --- | --- |
| CMAAD | 31 | 12 | 32 | Left/Right | 14 | Chinese |
| KUL | 16 | 8 | 64 | Left/Right | 48 | Dutch |

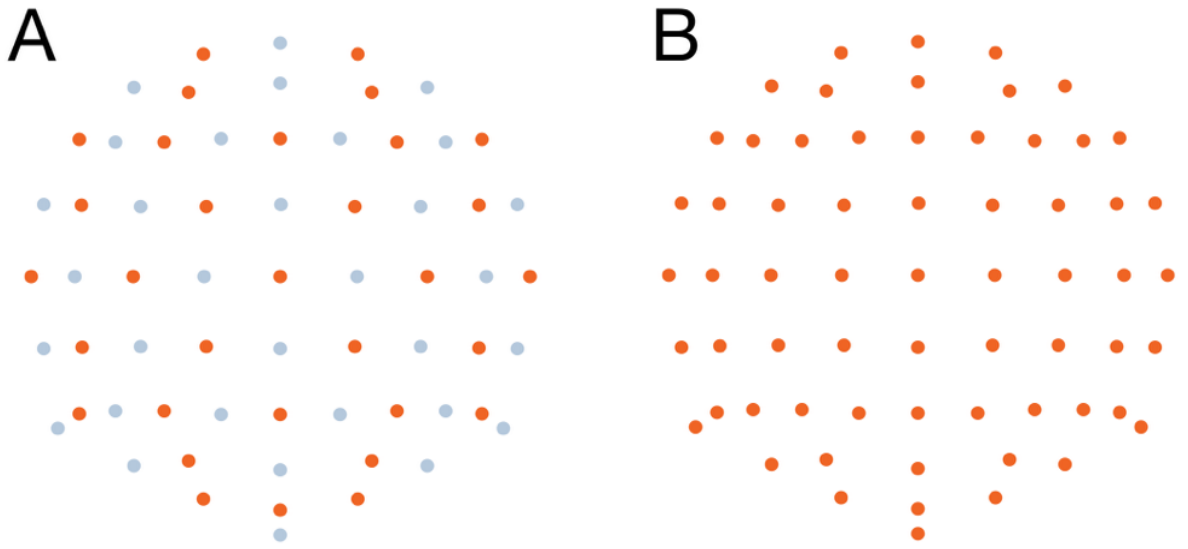

Fig. 3. Electrode position. (A) 32 electrode positions selected in CMAAD Dataset. (B) 64 electrode positions selected in KUL Dataset. Due to the difference in the number of channels among the datasets, the electrode positions from the 64-lead system were used as the foundational canvas. Orange indicates selected electrode positions.

TABLE II
NETWORK CONFIGURATION AND PARAMETERS

| Modules | Layers | Value |
| --- | --- | --- |
| BottleNeck | Temporal Conv $\mathrm{Conv}_t(\cdot)$ | $40, (1, 25)$ |
| | Spatial Conv $\mathrm{Conv}_s(\cdot)$ | $40, (C, 1)$ |
| | Patches | $K = 75, S = 15$ |
| | Feature Compression Layer $\mathrm{proj}_a(\cdot)$ | $64, (1,1)$ |
| | Bottleneck MLP | $16, 64$ |
| PathFlow | MHA layer | $heads = 4$ |
| | MoE | $l = 16, k = 4$ |
| | Expert $\mathrm{MLP}_e^l(\cdot)$ | $64, 64$ |
| | Encoder Block $f(\cdot)$ | $u = 6$ |

- **CMAAD.** Our self-collected dataset contains EEG recordings from 31 healthy right-handed participants (aged 17–32, 15 males and 16 females). All participants provided written informed consent prior to the experiment. The study was conducted in accordance with the Declaration of Helsinki and approved by the Ethics Committee of West China Hospital, Sichuan University (Approval No. #2024582). The experiments were performed in a soundproof room, where the auditory stimuli consisted of mixed male and female speech signals. To minimize gaze-related risks, participants were instructed to fixate on a specific point on the blank white wall throughout the experiment. They were required to sustain auditory attention to a target speech stream, guided by directly cued masking. Each participant completed 12 trials of mixed speech stimulation, each lasting 69 seconds. EEG data were recorded using the Enobio system (NE Neuroelectrics, Spain) from 32 electrodes positioned according to the international 10–20 system, with a sampling rate of 500 Hz.
- **KUL.** This dataset was collected by the Department of Neurosciences and the Department of Electrical Engineering at KU Leuven, Belgium. It includes EEG recordings from 16 normal-hearing participants. The experiments were conducted under two conditions: dichotic listening and head-related transfer function. The stimuli consisted of four Dutch short stories, with participants instructed to alternately attend to the left or right ear across trials, followed by comprehension questions after each presentation. EEG data were recorded using the BioSemi ActiveTwo system (64 channels, 8196 Hz). Each participant completed 8 trials, each lasting approximately 6 minutes, resulting in about 48 minutes of EEG recordings per participant.

***2) Preprocessing.*** To ensure fairness across experiments on different EEG datasets, we adopted a consistent decision-window segmentation strategy and applied dataset-specific preprocessing. For the CMAAD dataset, EEG signals were re-referenced to the average, band-pass filtered between 0.4–32 Hz, and cleaned of ocular and other artifacts using independent component analysis (ICA) [34]. The signals were then segmented into non-overlapping 1-second windows, resulting in a total of 828 decision windows per subject. For the KUL dataset, EEG signals were first high-pass filtered at 0.5 Hz and downsampled to 128 Hz, followed by artifact removal using multi-channel Wiener filtering (MWF). The data were similarly segmented into non-overlapping 1-second windows, yielding a total of 3104 decision windows.

***3) Evaluation.*** In AAD, our primary task is to determine the direction of attention (left or right), which is a binary classification problem. Model evaluation was performed at the decision-window level, using accuracy (ACC), area under the receiver operating characteristic curve (AUC), F1-score, specificity (SPE), and sensitivity (SEN) as performance metrics. To assess the model’s generalization to unseen data under open-world BCI scenarios, we designed two evaluation protocols:

- **Cross-trial generalization.** Since each trial contains only one class, we employed a leave-two-trials-out validation scheme to comprehensively evaluate the model’s discriminative ability across different source directions. In each run, two trials from different classes were randomly selected as the test set, with the remainder used for training. This process was repeated five times to ensure stability of the results.
- **Cross-subject generalization.** To rigorously evaluate inter-subject generalization, we adopted leave-one-subject-out cross-validation. Specifically, 31-fold cross-validation was conducted on the CMAAD dataset, and 16-fold cross-validation on the KUL dataset.

***4) Implementation details.*** All experiments were conducted on a single RTX 4090 GPU. We trained the entire network with a batch size of 256 for 300 epochs. The Adam optimizer was used, with learning rates set to $5 \times 10^{-4}$ for cross-trial training and $2 \times 10^{-4}$ for cross-subject training. Cross-entropy loss was employed as the objective function. The detailed network architecture parameters are summarized in Table II.

TABLE III
THE RESULTS OF BOTTLEFLOW AND SOME REPRESENTATIVE METHODS UNDER CROSS-TRIAL AND CROSS-SUBJECT GENERALIZATION SETTINGS.

| Datasets | Type | Methods | Cross-Trials | | | | | Cross-Subs | | | | |
|---|---|---|---|---|---|---|---|---|---|---|---|---|
| | | | ACC (%) | AUC (%) | F1 (%) | SEN (%) | SPE (%) | ACC (%) | AUC (%) | F1 (%) | SEN (%) | SPE (%) |
| CMAAD | public | Transformer | 56.64 ±5.22 | 53.52 ±7.40 | 56.30 ±4.93 | 57.70 ±6.65 | 55.58± 9.64 | 51.99 ±2.19 | 50.34 ±3.12 | 52.68 ±3.41 | 53.24 ±5.10 | 50.70± 5.48 |
| | | EEGNet | 64.37 ±11.18 | 59.75 ±20.20 | 60.67 ±16.29 | 66.58 ±17.30 | 62.15± 18.63 | 55.01 ±7.07 | 55.50 ±11.76 | 53.20 ±11.94 | 56.12 ±19.34 | 53.93± 21.49 |
| | | EEGConformer | 66.19 ±12.60 | 65.46 ±18.54 | 63.40 ±17.80 | 67.52 ±20.53 | 64.85± 19.70 | 56.13 ±8.44 | 56.72 ±13.04 | 56.01 ±12.24 | 58.81 ±20.04 | 53.17± 24.62 |
| | specific | DBPNet | 67.24 ±12.09 | 70.12 ±15.13 | 61.49 ±19.08 | 64.55 ±20.57 | 69.93± 14.96 | 55.75 ±5.44 | 55.64 ±9.08 | 52.53 ±19.23 | 58.33 ±28.77 | 52.23± 27.49 |
| | | M-DBPNet | 68.21 ±11.04 | 68.57 ±15.53 | 64.54 ±14.58 | 68.00 ±16.06 | 68.44± 16.84 | 57.03 ±7.11 | 58.05 ±11.26 | 54.32 ±14.65 | 56.03 ±22.78 | 57.35± 24.31 |
| | | DARNet | 69.01 ±11.61 | 66.50 ±17.13 | 67.23 ±14.95 | 71.93 ±16.15 | 66.09± 16.93 | 56.45 ±7.71 | 56.67 ±11.48 | 59.61 ±8.74 | 66.23 ±19.36 | 46.95± 22.81 |
| | **Ours** | | **74.10** ±11.21 | **74.81** ±14.30 | **71.13** ±21.31 | **74.25** ±14.24 | **73.94**± 19.30 | **62.72** ±6.67 | **64.95** ±9.05 | **64.06** ±7.42 | **67.34** ±14.41 | **57.84**± 17.50 |
| KUL | public | Transformer | 52.71 ±4.94 | 51.70 ±7.54 | 50.10 ±6.50 | 49.04 ±8.16 | 56.37± 9.03 | 59.95 ±8.01 | 66.45 ±12.69 | 61.17 ±8.88 | 65.03 ±17.44 | 54.87± 21.26 |
| | | EEGNet | 67.45 ±17.57 | 67.42 ±23.85 | 66.30 ±17.88 | 68.72 ±16.75 | 66.17± 23.16 | 69.16 ±14.76 | 79.44 ±16.26 | 68.92 ±15.86 | 71.33 ±23.06 | 66.99± 32.52 |
| | | EEGConformer | 67.68 ±18.43 | 68.08 ±22.79 | 65.28 ±20.58 | 66.02 ±21.75 | 69.34± 19.19 | 70.44 ±14.85 | 77.69 ±17.82 | 70.45 ±17.96 | 75.41 ±23.29 | 65.48± 29.10 |
| | specific | DBPNet | 62.52 ±16.39 | 65.27 ±23.62 | 57.19 ±22.69 | 58.93 ±23.30 | 66.10± 16.30 | 67.93 ±10.39 | 76.49 ±13.38 | 68.85 ±9.29 | 70.91 ±14.45 | 64.96± 23.52 |
| | | M-DBPNet | 71.20 ±18.01 | 73.61 ±21.35 | 69.43 ±20.18 | 71.55 ±21.17 | 70.85± 21.27 | 69.35 ±12.12 | 76.43 ±15.69 | 72.28 ±8.96 | 77.84 ±10.63 | 60.87± 25.29 |
| | | DARNet | 69.38 ±18.60 | 68.88 ±24.89 | 66.77 ±22.62 | 70.72 ±23.18 | 68.05± 25.02 | 70.06 ±13.82 | 76.68 ±15.81 | 71.95 ±12.79 | 76.14 ±14.28 | 63.98± 20.75 |
| | **Ours** | | **76.81** ±14.86 | **80.93** ±16.39 | **74.78** ±17.53 | **73.68** ±18.87 | **79.94**± 12.60 | **74.15** ±14.05 | **78.88** ±18.08 | **71.09** ±21.42 | **72.55** ±25.90 | **75.75**± 19.10 |

TABLE IV
RESULTS OF THE ABLATION STUDIES

| Datasets | BottleNeck | BottleNeck w/o Neck mlp | PathFlow | PathFlow* w/o moe | ACC (%) | AUC (%) | F1 (%) | SEN (%) | SPE (%) |
|---|---|---|---|---|---|---|---|---|---|
| **AAD** | √ | | √ | | 74.10± 11.21 | 74.81± 14.30 | 71.13± 21.31 | 74.25± 14.24 | 73.94± 19.30 |
| | √ | | | √ | 70.54± 13.77 | 68.92± 20.36 | 67.69± 16.63 | 70.88± 17.89 | 70.20± 20.25 |
| | √ | | | | 71.35± 15.31 | 71.29± 19.39 | 67.79± 17.99 | 69.52± 17.86 | 73.18± 21.19 |
| | | √ | √ | | 72.77± 14.05 | 71.63± 18.28 | 71.07± 16.63 | 74.40± 17.53 | 71.14± 18.30 |
| | | | √ | | 57.18± 5.29 | 54.44± 7.80 | 56.61± 6.88 | 57.87± 9.22 | 56.48± 9.56 |
| **KUL** | √ | | √ | | 76.81± 14.86 | 80.93± 16.39 | 74.78± 17.53 | 73.68± 18.87 | 79.94± 12.60 |
| | √ | | | √ | 67.93± 19.88 | 68.82± 24.00 | 66.56± 22.03 | 67.21± 22.20 | 68.65± 21.02 |
| | √ | | | | 71.11± 16.92 | 73.26± 19.41 | 70.32± 17.69 | 71.31± 17.90 | 70.90± 18.09 |
| | | √ | √ | | 68.85± 19.00 | 69.74± 22.36 | 67.03± 20.89 | 66.38± 22.32 | 71.33± 17.75 |
| | | | √ | | 51.72± 2.82 | 50.06± 4.02 | 50.29± 6.00 | 50.51± 8.30 | 52.93± 6.81 |

## *B. Comparison with Representative Methods*

To validate the effectiveness of the proposed BottleFlow model, we compared it with two categories of representative models: widely used EEG classification models (Transformer [33], EEGNet[35], EEGConformer [36]) and AAD-specific models (DBPNet [8], M-DBPNet [15], DARNet [10]). In addition, some comparison methods employed Common Spatial Pattern (CSP) [37] as a coarse feature extractor. Regardless of whether their original implementations used the entire dataset, in our reproduction we strictly fitted the CSP transformation matrix using only the training data and their corresponding labels. This matrix was then applied to project and extract features from the training data, and the same projection matrix was used on the test data to avoid potential data leakage and ensure experimental fairness.

Transformer [33]: A sequence modeling architecture based on self-attention, capable of effectively capturing long-range dependencies in EEG signals, and widely applied in BCI tasks for its strong representational ability.

EEGNet [35]: A lightweight convolutional neural network that extracts temporal and spatial features through successive

TABLE V
EFFECTS OF DECISION WINDOW LENGTH ON AUDITORY DECODING PERFORMANCE

| Datasets | window | Cross-Trials | | | | | Cross-Subs | | | | |
|---|---|---|---|---|---|---|---|---|---|---|---|
| | | ACC (%) | AUC (%) | F1 (%) | SEN (%) | SPE (%) | ACC (%) | AUC (%) | F1 (%) | SEN (%) | SPE (%) |
| CMAAD | 0.5 | 70.86 ±12.29 | 72.32 ±15.34 | 68.74 ±14.59 | 71.27 ±15.66 | 70.46± 17.01 | 57.06± 6.60 | 57.48± 10.31 | 58.32± 8.21 | 61.50± 15.76 | 52.25± 19.26 |
| | 1 | 74.10 ±11.21 | 74.81 ±14.30 | 71.13 ±21.31 | 74.25 ±14.24 | 73.94± 19.30 | 62.72± 6.67 | 64.95± 9.05 | 64.06± 7.42 | 67.34± 14.41 | 57.84± 17.50 |
| | 2 | 71.95 ±13.62 | 69.77 ±19.50 | 67.77 ±17.79 | 69.66 ±18.18 | 74.24± 17.15 | 62.51± 9.30 | 63.02± 13.46 | 61.71± 14.08 | 63.69± 19.61 | 60.60± 23.07 |
| | 3 | 68.38 ±10.74 | 66.68 ±15.76 | 65.70 ±12.74 | 67.03 ±15.06 | 69.73± 14.86 | 60.72± 9.34 | 59.60± 16.11 | 58.43± 16.52 | 60.01± 22.86 | 60.39± 26.21 |
| KUL | 1 | 76.81 ±14.86 | 80.93 ±16.39 | 74.78 ±17.53 | 73.68 ±18.87 | 79.94± 12.60 | 74.15± 14.05 | 78.88± 18.08 | 71.09± 21.42 | 72.55± 25.90 | 75.75± 19.10 |
| | 2 | 69.65 ±19.93 | 69.62 ±24.66 | 65.78 ±24.30 | 65.62 ±25.30 | 73.68± 16.66 | 77.40± 13.29 | 82.18± 14.41 | 78.10± 12.76 | 80.50± 14.97 | 74.31± 20.26 |
| | 3 | 57.00 ±8.02 | 55.35 ±11.37 | 52.89 ±12.05 | 53.35 ±14.77 | 60.65± 10.65 | 78.97± 13.50 | 82.75± 16.51 | 76.41± 20.95 | 77.71± 23.70 | 80.22± 14.57 |

convolutional operations, and has been extensively adopted in EEG classification tasks.

EEGConformer [36]: A hybrid architecture combining convolution and self-attention, which captures local spatio-temporal patterns while modeling global dependencies, thereby enhancing EEG representations.

DBPNet[8]: A dual-branch parallel network, where a temporal-attention branch extracts temporal features and a frequency-residual branch extracts spectral features, with both fused for auditory attention binary classification.

M-DBPNet [15]: An information-fusion framework based on Mamba, designed to improve generalization in cross-trial auditory attention decoding.

DARNet[10]: A dual-attention refinement network with spatio-temporal structures, consisting of a spatio-temporal construction module, a dual-attention refinement module, and a feature fusion module for auditory attention detection.

The comparative results under different generalization settings are presented in Tables III. We observed that, for single-architecture models, convolution-based EEGNet and self-attention-based Transformer formed a clear contrast: EEGNet consistently achieved superior performance, while the hybrid EEGConformer, which integrates both mechanisms, exhibited slightly stronger performance. Transformer’s global self-attention and strong fitting capacity cause it to overemphasize the abundant noise in EEG signals, leading to overfitting and indirectly supporting our view that merely increasing model capacity can result in shortcut learning.

Moreover, under the cross-trial generalization setting, BottleFlow consistently outperforms the previous best method, achieving ACC improvements of 5.09%/5.61% across the two datasets. Under the more challenging cross-subject generalization setting, BottleFlow maintains a clear performance advantage, with improvements of 5.69%/3.71%, whereas most competing methods exhibit substantial performance degradation, particularly on the CMAAD dataset. Repeated-measures ANOVA based on subject-level mean accuracy revealed a significant main effect of model across all four dataset–evaluation setting combinations (all $p < 0.001$), partial $\eta_p^2 = 0.306—0.463$ The normality of the paired differences was assessed using the Shapiro–Wilk test. Two-sided paired-samples $t$-tests were used when the normality assumption was satisfied; otherwise, two-sided Wilcoxon signed-rank tests were applied. After Holm–Bonferroni correction, BottleFlow significantly outperformed the baseline models in all 24 comparisons (all adjusted $p < 0.05$).

These results suggest that traditional methods tend to rely on overfitted, sample-specific features to improve training performance, which limits their generalization to unseen heterogeneous samples. In contrast, BottleFlow effectively suppresses heterogeneity-induced noise while focusing on capturing robust, task-relevant representations underlying auditory attention patterns. Consequently, our method demonstrates robust performance across both cross-trial and cross-subject generalization settings.

## *C. Ablation Study*

As described earlier, we adopt a Transformer as the backbone network and progressively enhance and refine it with the proposed BottleFlow modules. The overall architecture consists of two key components: the BottleNeck module and the PathFlow module. Specifically, the BottleNeck module is designed to suppress spatiotemporal noise, thereby encouraging cleaner and more task-relevant representations. In the subsequent PathFlow module, we employ a customized adaptive routing strategy to dynamically learn domain-adaptive task-relevant representations. To clearly demonstrate the independent contribution of each module, we conducted a series of ablation studies, where the related results are summarized in Table IV.

**Ablation on the BottleNeck module.** As shown in the fifth/tenth rows of Table IV, the BottleNeck module significantly enhances performance, yielding improvements of 16.92%/25.09% across the two datasets, which highlights its superiority in extracting task-relevant representations from low-SNR EEG signals. To further validate the role of NeckMLP within the BottleNeck, we conducted additional ablation. As reported in the fourth/ninth rows of Table IV, the NeckMLP contributed accuracy gains of 1.33%/7.96%. Although the improvement is relatively modest on the first dataset, the larger gain on the second dataset suggests that the NeckMLP provides additional suppression of residual noise.

**Ablation on the PathFlow module. P**athFlow refines the Transformer architecture by replacing the conventional feed-forward network (FFN) with a mixture-of-experts (MoE)

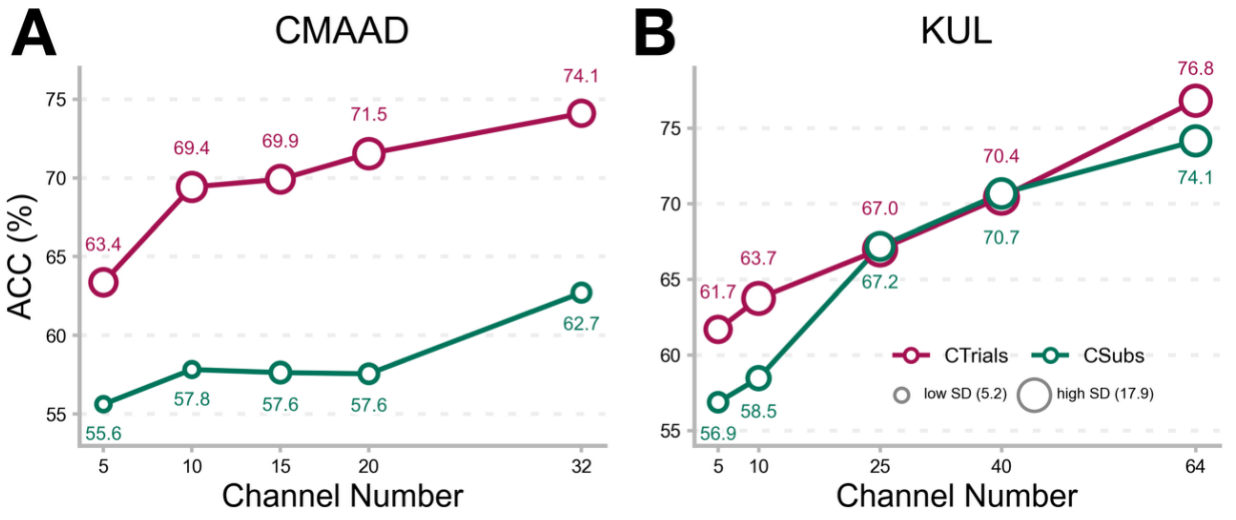

Fig. 4. Effect of channel number $C$ on AAD performance. Decoding accuracy (ACC) is reported under cross-trial and cross-subject evaluation settings on the CMAAD and KUL datasets.

TABLE VI
DECODING PERFORMANCE UNDER DIFFERENT NOISE LEVELS

| **Method** | | **Metrics (%)** | | | | |
|---|---|---|---|---|---|---|
| | | **ACC** | **AUC** | **F1** | **SEN** | **SPE** |
| BottleFlow | *P1* | 71.27±12.37 | 71.26±15.23 | 70.43±13.42 | 72.76±13.53 | 69.78±17.42 |
| | *P2* | 74.10±11.21 | 74.81±14.30 | 71.13±21.31 | 74.25±14.24 | 73.94±19.30 |
| DARNet | *P1* | 61.11±8.80 | 56.34±14.28 | 61.28±9.43 | 66.51±15.39 | 55.71±20.56 |
| | *P2* | 69.01±11.61 | 66.50±17.13 | 67.23±14.95 | 71.93±16.15 | 66.09±16.93 |

* Input: P1, filtered-only EEG; P2, fully preprocessed EEG.

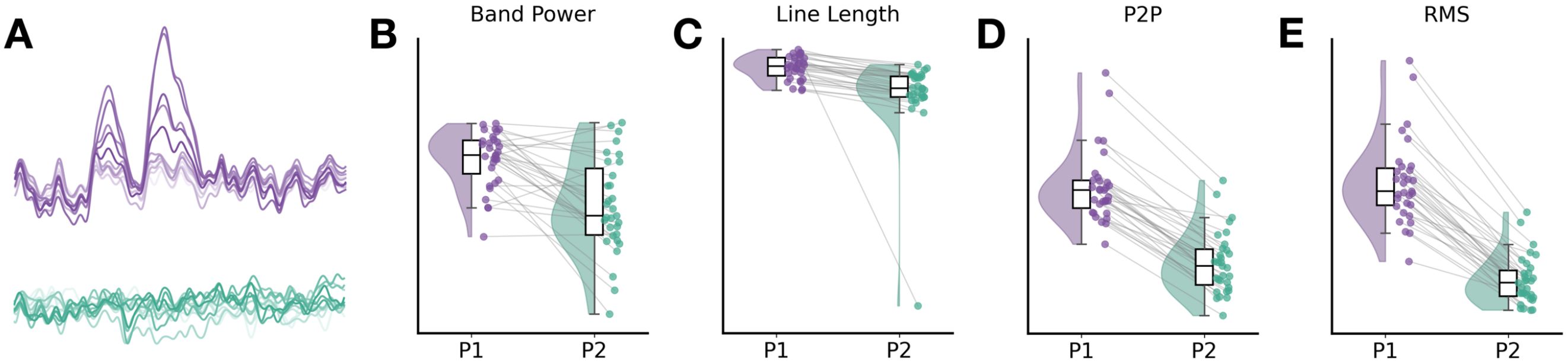

Fig. 5. Comparison of EEG signal quality under different noise levels on CMAAD. (A) Representative EEG waveforms. (B–E) Distributions of low-frequency band power, line length, peak-to-peak amplitude (P2P), and root mean square (RMS) for filtered-only EEG (*P1*) and fully preprocessed EEG (*P2*).

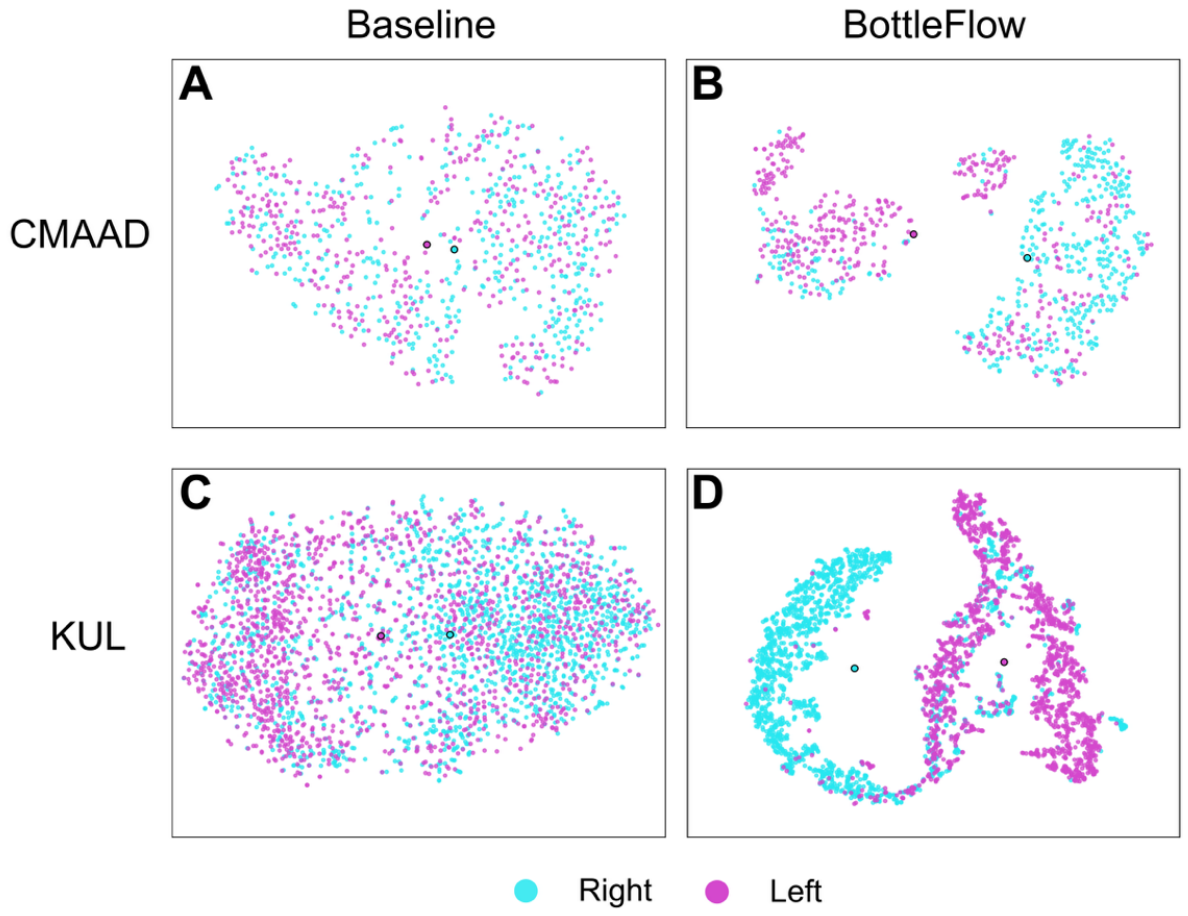

Fig. 6. Comparison of t-SNE maps. (A) CM-AAD dataset with baseline. (B) CM-AAD dataset with BottleFlow. (C) KUL dataset with baseline. (D) KUL dataset with BottleFlow. Compared to the baseline (left column), BottleFlow (right column) exhibits significant superiority across both datasets.

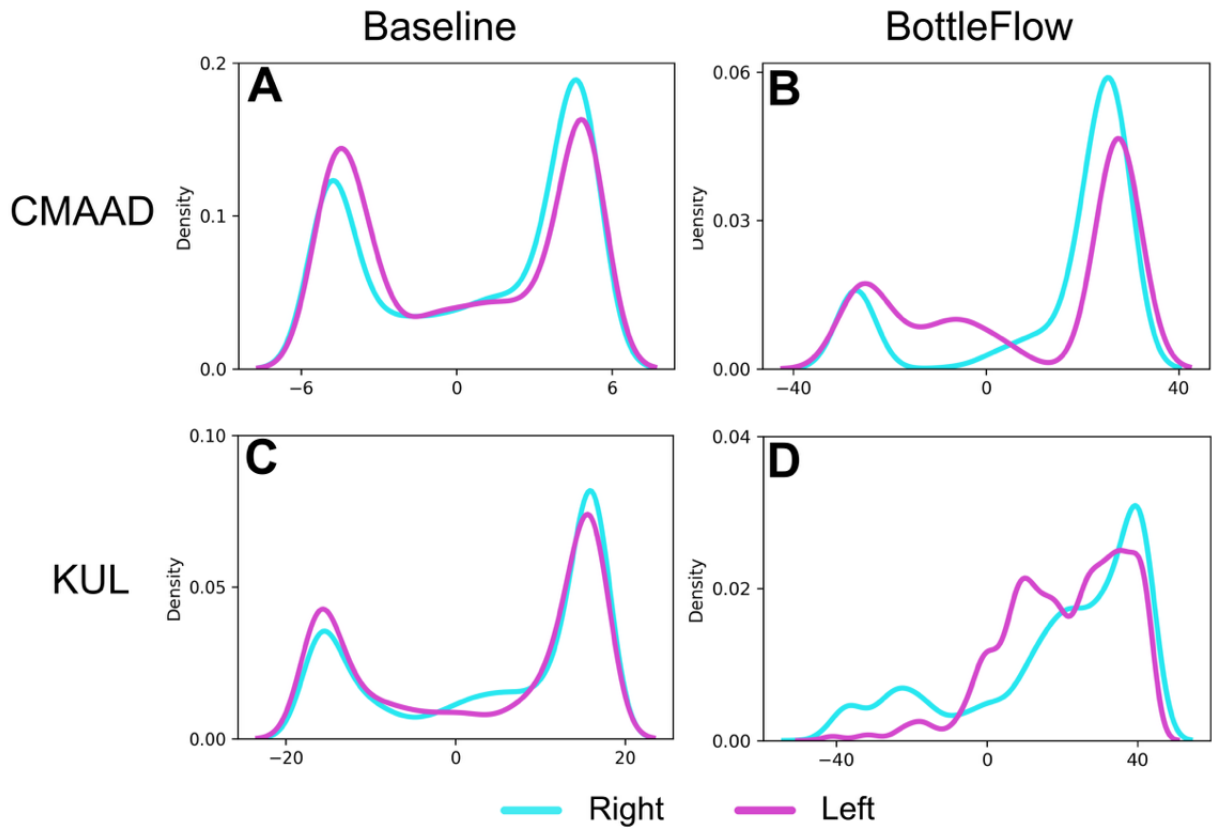

Fig. 7. Comparison of the feature margin distribution maps. (A) CM-AAD dataset with baseline. (B) CM-AAD dataset with BottleFlow. (C) KUL dataset with baseline. (D) KUL dataset with BottleFlow. Compared to the baseline (left column), BottleFlow (right column) effectively reduces intra-class distances, increases inter-class distances, and significantly lowers the risk of misclassification across both datasets.

structure. To isolate the contribution of MoE, we replaced PathFlow with a standard Transformer block consisting of multi-head attention (MHA) and FFN, denoted as PathFlow*. As shown in the second/seventh rows of Table IV, introducing MoE improves ACC by 3.56%/8.88% across the two datasets. We further removed the entire PathFlow module (Table IV, Rows 3/8) to evaluate its overall contribution, resulting in gains of 2.75%/5.70%. Notably, replacing PathFlow with the standard Transformer block causes a larger performance drop than removing PathFlow entirely, suggesting that conventional FFN may encourage the model to capture distribution-specific patterns. In contrast, MoE-based PathFlow provides adaptive transformation paths, enabling better adaptation to distribution shifts and improving generalization.

## *D. Effectiveness of Decision Window Length*

We conducted comparative experiments with different decision window lengths (0.5 s, 1 s, 2 s, 3 s) to investigate the temporal characteristics of attention decoding. On the KUL dataset, results obtained with a 0.5 s window approached the chance level of binary classification and were therefore excluded from the table. As shown in Table V, peak performance was consistently achieved with a 1s window across both datasets under the cross-trial generalization setting. This finding aligns with previous reports suggesting that the stabilization period of top-down attentional switching typically falls within 0.5–1.2s[38], [39]. Moreover, we observed distinct trends as the window length increased from 1 s to 3 s under different generalization settings. In the cross-trial setting, source localization accuracy decreased rather than improved, while in the cross-subject setting, window length had little impact on the CMAAD dataset but led to accuracy gains on the KUL dataset.

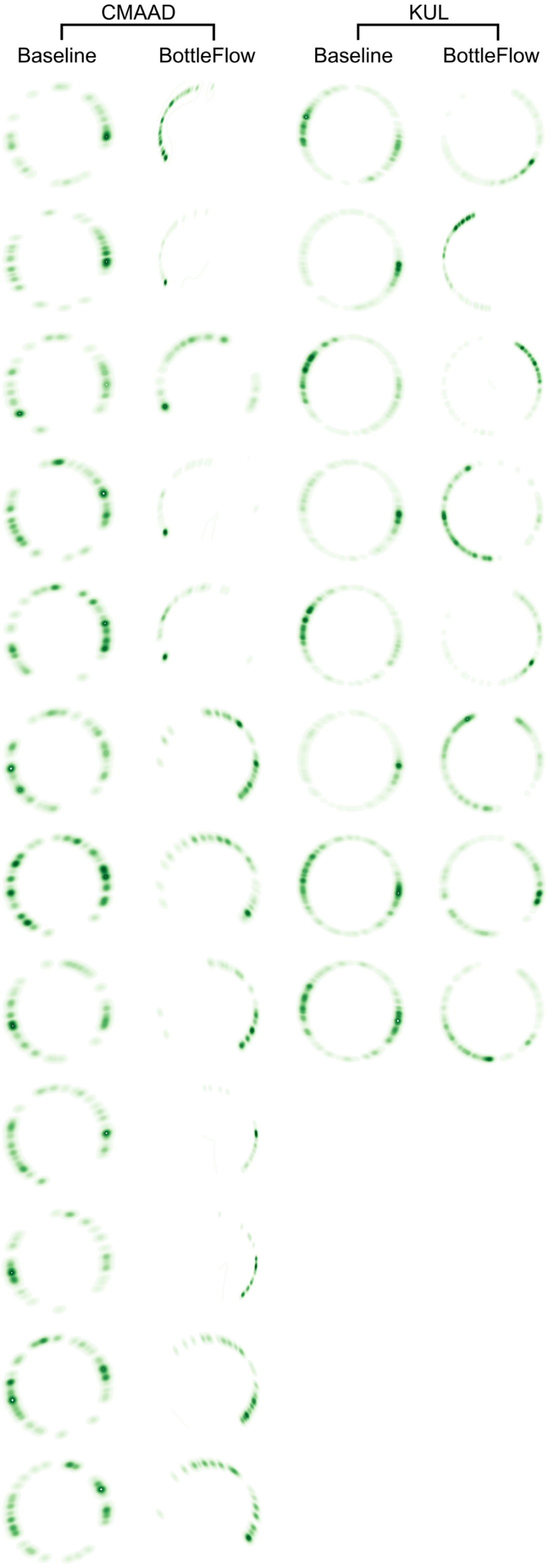

Fig. 8. Representation distributions of the Baseline and BottleFlow. BottleFlow yields more localized and intra-trial compact representations, indicating improved dynamic noise suppression and domain-adaptive task-relevant representation learning.

A possible explanation is that in the cross-trial generalization setting, longer windows, though theoretically providing more speech-related information, also accumulate attentional drifts and temporal non-stationarity, which reduce the overall SNR and consequently impair performance. In contrast, under the cross-subject setting, performance variation was more dependent on dataset characteristics. For the CMAAD dataset, large inter-subject variability exacerbated noise accumulation, and longer windows failed to mitigate this effect, resulting in no noticeable improvement and an overall lower accuracy compared to the cross-trial setting. By contrast, in the KUL dataset, inter-subject attention patterns were more consistent, which partly alleviated inter-trial non-stationarity and noise fluctuations. As a result, longer windows improved feature stability, thereby enhancing cross-subject performance and even surpassing cross-trial results.

### *E. Effectiveness of Channel Number*

The channel number $C$ determines how much spatial information from EEG signals is available to the model during decoding. To evaluate the dependence of BottleFlow on spatial coverage and its robustness under reduced-channel settings, we vary $C$ over $\{5, 10, 15, 20, 32\}$ on CMAAD and $\{5, 10, 25, 40, 64\}$ on KUL, and report ACC under cross-trial and cross-subject settings in Fig. 4. The results show three main observations:

**(1) More channels improve decoding robustness.** Increasing $C$ generally improves ACC on both datasets, indicating that richer spatial EEG information helps BottleFlow learn more robust representations. This trend is observed under both cross-trial and cross-subject settings. **(2) BottleFlow remains effective under reduced-channel settings.** When using approximately 62.5% of the full channels, i.e., 20/32 channels on CMAAD and 40/64 channels on KUL, BottleFlow still retains over 90% of its full-channel performance. This suggests its potential for practical and convenient reduced-channel EEG acquisition. (3) **The sensitivity to channel number differs across datasets.** On CMAAD, performance becomes relatively stable within the 10–20 channel range, suggesting that a moderate number of channels can already capture sufficient spatial information. In contrast, KUL benefits more prominently from additional channels, especially under the cross-subject setting, indicating that denser spatial sampling may be more helpful for learning subject-generalizable EEG representations.

### *F. Robustness to Noise-Level Variations*

To evaluate the influence of noise level on decoding performance, we compare two preprocessing settings on CMAAD: (1) ***P1***, which denotes EEG processed only by filtering, and (2) ***P2***, which denotes fully preprocessed EEG with filtering and ICA artifact removal. Since the public KUL dataset does not provide raw EEG, this analysis is conducted only on CMAAD.

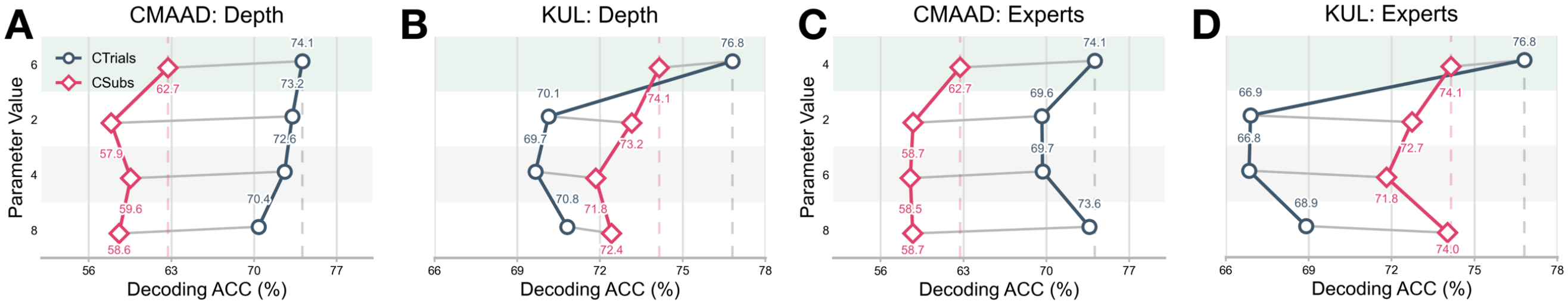

Fig. 9. Sensitivity analysis of PathFlow hyper-parameters, including Transformer depth and the number of activated experts.

As shown in Fig. 5, *P1* exhibits larger fluctuations and higher noise-related indicators, including low-frequency band power (1–4 Hz), line length, P2P, and RMS. Table VI shows that BottleFlow is less affected by increased noise, with ACC decreasing from 74.10% to 71.28%, whereas DARNet [10], the previous best-performing AAD method, drops more sharply from 71.59% to 61.11%. These results indicate that BottleFlow can better preserve task-relevant information under noisier EEG conditions.

## *G. Visualization*

To comprehensively demonstrate the superior performance of BottleFlow, we compared it with baseline methods under the cross-subject generalization setting using t-SNE plots, kernel density estimations, and feature distribution visualizations. As shown in Fig. 6, the first row presents two t-SNE [40] visualizations of class distributions on the CMAAD dataset, while the second row illustrates feature distributions on the KUL dataset. Comparing the first and second columns, it is clear that, relative to baseline methods, our approach yields more distinct inter-class boundaries and tighter intra-class clusters. This observation indicates that the proposed information condensation mechanism effectively enhances class separability, thereby improving attention localization accuracy.

In Fig. 7 we further visualize the margin distribution of the output features. The margin for each sample is defined as $d_{inter} - d_{intra}$, where $d_{intra}$ denotes the distance from the sample to its own class prototype and $d_{inter}$ the distance to the opposite class prototype. Along the horizontal axis, a clear trend emerges: compared with baseline methods, BottleFlow generates features with larger inter-class prototype distances. Along the vertical axis, BottleFlow ensures that more samples are tightly clustered around their respective prototypes, reflecting strong intra-class compactness. Only a small proportion of samples deviate from their class prototype, and the deviations are noticeably smaller than those under baseline methods. In contrast, the baseline shows nearly symmetric distributions across the two classes, suggesting reliance on spurious shortcuts unrelated to auditory attention rather than meaningful attention-related features. Collectively, these findings confirm that by integrating BottleNeck and PathFlow, BottleFlow effectively facilitates the discovery of attention-related features while mitigating overfitting to irrelevant noise or shifts.

Since EEG domain boundaries are inherently ambiguous and difficult to predefine, we treat each trial as a proxy domain reflecting trial-level nonstationary distributional variation. Based on this setting, Fig. 8 evaluates the domain adaptability of the learned representations on the CMAAD and KUL datasets. Specifically, following Wang et al. [41], we project attention representations onto a unit circle via t-SNE. Across both datasets, a consistent trend emerges: baseline representations exhibit diffuse distributions along the unit space across trials, indicating that they remain significantly affected by dynamic noise and struggle to form stable task-relevant representations. In contrast, BottleFlow’s representations exhibit clear, localized clustering. This demonstrates the model's capacity to adapt to non-stationary distributional shifts, effectively routing data to form distinct, domain-aware representational subspaces. Furthermore, the uneven distribution of trials across clusters further supports our core hypothesis that the number and boundaries of source domains are uncertain and highly nonlinear, and thus cannot be captured by simple predefined priors.

## *H. Sensitivity to Hyper-parameters*

The depth of PathFlow determines its representation transformation capacity, while the number of activated experts controls the diversity of adaptive routing paths. To evaluate the sensitivity of BottleFlow to these two hyper-parameters, we vary both Transformer depth and expert number over {2,4,6,8}, and report ACC under cross-trial and cross-subject settings in Fig. 9.

**Moderate depth gives the best robustness.** When *Depth* = 6, BottleFlow achieves the best performance on CMAAD and KUL, reaching 74.1%/62.7% and 76.8%/74.1%, respectively. Shallower models may lack sufficient transformation capacity, while deeper models bring no further gains and may introduce redundant transformations.

**A small number of experts is sufficient.** When *Expert* = 4, BottleFlow obtains the best or near-best performance on both datasets. Increasing the number of experts does not consistently improve ACC, suggesting that excessive routing paths may introduce redundancy and increase optimization difficulty.

Overall, PathFlow benefits from moderate model capacity and routing diversity, with *Depth* = 6 and *Expert* = 4 providing a good trade-off between performance and complexity.

# IV. LIMITATIONS AND FUTURE WORK

Although our model demonstrates state-of-the-art performance on a 1-second time window, its architecture relies on a relatively large number of sampling points, resulting in suboptimal performance under lower-latency or low-sampling-rate conditions. Furthermore, we observed that existing methods remain inadequate in cross-subject scenarios, with considerable variance in decoding performance across participants. This suggests that the transferable auditory attention patterns learned by the model are not yet sufficiently stable. Therefore, we plan to explore this promising direction in future research, aiming to achieve robust transfer under more challenging open-world conditions.

## V. Conclusion

We proposed BottleFlow, an information condensation framework designed to mitigate the tendency of models to overfit task-irrelevant variations in low-SNR EEG data and to address unpredictable distribution shifts induced by non-stationary neural dynamics. By integrating coarse-grained spatiotemporal compression with fine-grained adaptive routing, BottleFlow suppresses the model’s excessive attention to task-irrelevant noise while adaptively learning domain-adaptive task-relevant representations without requiring predefined domain boundaries. Experimental results under cross-trial and cross-subject settings demonstrate that BottleFlow enables adaptive condensation of task-relevant information from low-SNR EEG and achieves robust AAD performance in highly variable open-world scenarios, highlighting its potential to improve generalization and deployment reliability in open-world BCI systems.